\documentclass[longbibliography,twocolumn,aps,prb,showkeys,superscriptaddress,letterpaper]{revtex4-2}
\usepackage{amsmath}
\usepackage{amssymb}
\usepackage{graphicx}
\usepackage{orcidlink}

\newcommand{\Bc}{B_{\mathrm{canc}}}
\newcommand{\Beff}{B_{\mathrm{eff}}}

\begin{document}

\title{Effective exchange magnetic field of a spin-asymmetric Anderson impurity}

\author{Pablo S. Cornaglia\orcidlink{0000-0003-4991-6573}} 
\author{Armando A. Aligia\orcidlink{0000-0001-9647-3926}}

\affiliation{Instituto de Nanociencia y Nanotecnolog\'{\i}a CNEA-CONICET, GAIDI,
Centro At\'{o}mico Bariloche and Instituto Balseiro, 8400 Bariloche, Argentina}

\begin{abstract}
In several relevant experiments, including quantum dots coupled to ferromagnetic leads and magnetic molecules on surfaces studied by scanning tunneling microscopy combined with electron spin resonance, an exchange field induced by spin-polarized electrodes plays a central role.
The appropriate theoretical framework is generally the spin-polarized Anderson impurity model. However, experimental data are often analyzed using perturbative expressions for the exchange field beyond their regime of validity.
In this work we calculate the exchange field using the numerical renormalization
group, which is the state-of-the-art technique and can be applied in the
intermediate valence regime for which perturbation theory fails. We compare the
results with the perturbative expressions, which we improve, and a simple formalism developed for the non-magnetic regimes.
Our results provide a quantitative benchmark for extracting exchange fields from spectroscopic measurements and clarify the limitations of commonly used perturbative expressions.
\end{abstract}

\maketitle

\section{Introduction}

In recent years, the combination of electron spin resonance (ESR)
with scanning tunneling microscopy (STM) has been developed
as a powerful tool to study and control single spin states
in molecular systems on surfaces \cite{Yang19,Willke21,Zhang22,Wang23,Kot23,Kovarik24,Wang24,Huang25,Zhang26,Greule26,Greule26b}. In the experiments, it is found that
varying the d.c. bias voltage in the STM
junction shifts the resonance frequency of the spin transition.
Since the molecules are separated from the substrate by an insulating layer, it is reasonable to assume that the couplings to the tip for each spin are much larger than the corresponding ones to the surface, so that the localized spin is in equilibrium with the STM tip \cite{capac}.

Among different proposals \cite{Ast18,Lado17,Reina21,Reina23,Reina25,Urdaniz25}, the most reasonable interpretation seems to be that the
spin polarization of the magnetic STM tip induces an effective
exchange magnetic field $\Beff$  on the localized spin of the molecule
\cite{Zhang26,Greule26,Greule26b,Reina23,Reina25,Urdaniz25}. A similar physical
mechanism has been found before to be present in quantum dots
interacting with ferromagnetic leads
\cite{Martinek03,Martinek03b,Konig03,Choi04,Pasupathy04,Sindel07,simon2007kondo,Hauptmann08,Weymann10}.

The effective field $\Beff$ can be calculated using the impurity Anderson model.
%(IAM).
An accurate solution of this model requires either the Bethe ansatz (see, for example, Refs.~\cite{Aligia86,Tsve83}) or the numerical renormalization group (NRG) \cite{Bulla08}. Nevertheless, comparison with experiment is often performed using an approximate expression based on perturbation theory in the spin-dependent hybridization $V_\sigma$ [Eq.~(\ref{pert})] \cite{Zhang26,Greule26,Greule26b,Hauptmann08}. This expression diverges logarithmically at the charge degeneracy points of the isolated impurity ($V_\sigma=0$). Furthermore, recent experiments have reached parameter regimes close to this divergence \cite{Greule26}. Since the divergence signals the breakdown of perturbation theory, a more accurate treatment is required. This is the aim of the present work.

We calculate $\Beff$ for all impurity energies using NRG and compare the results with several perturbative expressions, including one we develop here, as well as with a simple approximation applicable in the complementary nonmagnetic regimes.
We find that an improved perturbative expression provides an accurate description well within the magnetic regime. In the nonmagnetic regimes, a simple formalism reproduces the qualitative behavior of $\Beff$ but with quantitative differences with the NRG results. In contrast, none of these simple approaches captures the behavior of
$\Beff$ in the crossover regions between the magnetic and nonmagnetic regimes.

We remark that while NRG calculations have been performed for similar models \cite{Martinek03b,Choi04,Sindel07,simon2007kondo,Weymann10}, none of them presents a calculation of $\Beff$ using NRG across the full range of impurity level energies.

The rest of the paper is organized as follows: Section~\ref{model} introduces the model and field conventions, and
Sec.~\ref{sec:data} presents the NRG results. Section~\ref{sec:approximations}
derives the limiting approximations, which are compared with NRG in
Sec.~\ref{sec:tests}. Section~\ref{sum} provides a summary and discussion.

\section{Model and definitions}

\label{model}

The model corresponds to a modification of the usual impurity Anderson model including spin-polarized leads and a magnetic field
\cite{Martinek03,Martinek03b,Konig03,Choi04,Pasupathy04,Sindel07,simon2007kondo,Hauptmann08,Weymann10}.

\begin{figure}[htb]
\centering
\includegraphics[width=\linewidth]{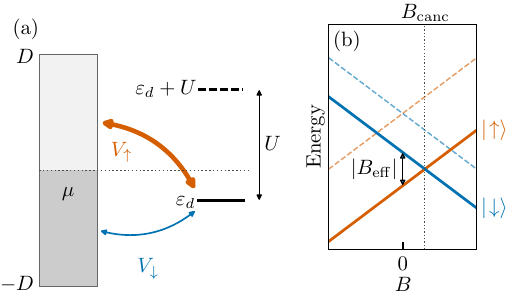}
\caption{(a) Spin-asymmetric Anderson model: a conduction band with a constant
density of states extending from $-D$ to $D$, filled up to the chemical potential $\mu$, is coupled to an
impurity with levels $\varepsilon_d$ and $\varepsilon_d+U$ through the
spin-dependent hybridization $V_\sigma$, with
$\Gamma_\sigma=\pi|V_\sigma|^2\rho_\sigma$ and
$\Gamma_\uparrow>\Gamma_\downarrow$ (arrow thickness).
(b) Energies of the impurity states $|\uparrow\rangle$ and
$|\downarrow\rangle$ as a function of the applied field $B$, without
(dashed) and with (solid) coupling to the lead, drawn for $\varepsilon_d$
slightly below $\mu$. The coupling shifts the two levels by different
amounts; they cross at $B_{\mathrm{canc}}=-B_{\mathrm{eff}}$.}
\label{scheme}
\end{figure}

The Hamiltonian is

\begin{eqnarray}
H &=&\sum_{k\sigma }\epsilon _{k\sigma }c_{k\sigma }^{\dagger }c_{k\sigma
}+\sum_{k\sigma }(V_{\sigma }d_{\sigma }^{\dagger }c_{k\sigma }+\mathrm{H.c.})  \notag \\
&&+\varepsilon _{d}\,(n_{\uparrow }+n_{\downarrow })+U\,n_{\uparrow
}n_{\downarrow }+B\,S_{z},  \notag \\
S_{z} &=&\tfrac{1}{2}(n_{\uparrow }-n_{\downarrow }),\text{ }n_{\sigma
}=d_{\sigma }^{\dagger }d_{\sigma }.  \label{ham}
\end{eqnarray}
In the present case, the conduction band energies $\epsilon _{k\sigma }$ and
the hybridization $V_{\sigma }$ depend on the spin $\sigma $.  Since $S_{z}$
has eigenvalues $\pm \tfrac{1}{2}$, the term $BS_{z}$ shifts the two spin
levels by $\pm B/2$. A scheme of the model is shown in Fig.~\ref{scheme}.

The hybridization is spin dependent and structureless. The bath enters
through $\mathrm{Im}\Delta _{\sigma }(0)=-\Gamma _{\sigma }$, so
$\Gamma_{\sigma }$ is the \emph{half-width} of the spin-$\sigma $ resonance: at $U=B=0
$, in the wide-band limit the impurity spectral function is $A_{\sigma }(\omega )=(\Gamma _{\sigma
}/\pi)/ \left[ (\omega -\varepsilon _{d})^{2}+\Gamma _{\sigma }^{2}\right]$.

Integrating out the non-interacting lead gives the hybridization function
\begin{align}
\Delta _{\sigma }(z) &=\sum_{k}\frac{|V_{\sigma }|^{2}}{z-\epsilon
_{k\sigma }},\notag \\
\Gamma _{\sigma }(\omega )&\equiv -\mathrm{Im}\Delta_{\sigma }(\omega +i0^{+})=\pi |V_{\sigma }|^{2}\rho _{\sigma }(\omega ),  \label{gam}
\end{align}
where $\rho _{\sigma }(\omega )$ is the spectral density of the conduction
states for spin $\sigma $. Thus the local impurity problem does not retain
independent information about the hopping amplitude and the lead density of
states: any two microscopic baths with the same $\Delta _{\sigma }(\omega )$
produce the same impurity dynamics. We assume constant $\rho _{\sigma }$
extending from $-D$ to $D$. Therefore $\Gamma _{\sigma }$ is also constant
and determines the coupling strength. The real part of $\Delta _{\sigma
}(z)$ is obtained from $\Gamma _{\sigma }$ through the Hilbert transform.

For later use, we define
\begin{eqnarray}
\bar{\Gamma} &=&\frac{\Gamma_{\uparrow }+\Gamma_{\downarrow }}{2},\text{ }\Delta \Gamma =\Gamma_{\uparrow }-\Gamma _{\downarrow },\notag \\
P &=&\frac{\Gamma_{\uparrow } - \Gamma_{\downarrow }}{\Gamma_{\uparrow}+\Gamma_{\downarrow }}=\frac{\Delta \Gamma }{2\bar{\Gamma}},  \label{def}
\end{eqnarray}
where $P$ is the polarization of the coupling. If $V_{\uparrow }=V_{\downarrow }
$, then $P=(\rho_{\uparrow }-\rho_{\downarrow })/(\rho_{\uparrow }+\rho_{\downarrow })$ is the lead polarization used in
Refs.~\cite{Zhang26,Greule26}.

For every $\varepsilon _{d}$, we define the cancelling field $B_{\mathrm{canc}}$  by
\begin{equation}
m(B_{\mathrm{canc}})\equiv n_{\uparrow }(B_{\mathrm{canc}})-n_{\downarrow
}(B_{\mathrm{canc}})=0,  \label{eq:def-Bc}
\end{equation}
and the field the bath exerts on the impurity is
\begin{equation}
\Beff(\varepsilon _{d}) = - \Bc(\varepsilon _{d}).
\label{eq:Beff}
\end{equation}
Both are odd about the particle-hole symmetric point.
Taking $\mu=0$ at the center of the band, the particle-hole transformation
$d_{\sigma}\rightarrow d_{\sigma}^{\dagger}$, $c_{k\sigma}\rightarrow -c_{\bar{k}\sigma}^{\dagger}$, with
$\epsilon_{\bar{k}\sigma}=-\epsilon_{k\sigma}$, maps $n_{\sigma}\rightarrow 1-n_{\sigma}$.
It maps $\varepsilon_{d}\rightarrow -U-\varepsilon_{d}$ and $B\rightarrow -B$.
%spectrum is symmetric 
Therefore, at $\varepsilon _{d}=-U/2$ and zero field,
$n_{\uparrow }=n_{\downarrow }=1/2$, and
\begin{equation}
B_{\mathrm{canc}}(-U/2)=0,\text{ } B_{\mathrm{canc}}(-U-\varepsilon _{d})=-B_{\mathrm{canc}}(\varepsilon _{d}).  \label{eq:ph}
\end{equation}

\section{Results}

\label{sec:data}

We take $U=1$ as the unit of energy and set the half-bandwidth to $D=10$.
In experiments, the chemical potential $\mu$ can be controlled by the gate voltage. For the NRG calculations, we take $\mu=0$. However, for a sufficiently large bandwidth, $D\gg\Gamma_\sigma$, the results depend only on the energy differences $\varepsilon_d-\mu$ and
$\varepsilon_d+U-\mu$.

\begin{figure}[htb]
\centering
\includegraphics[width=\linewidth]{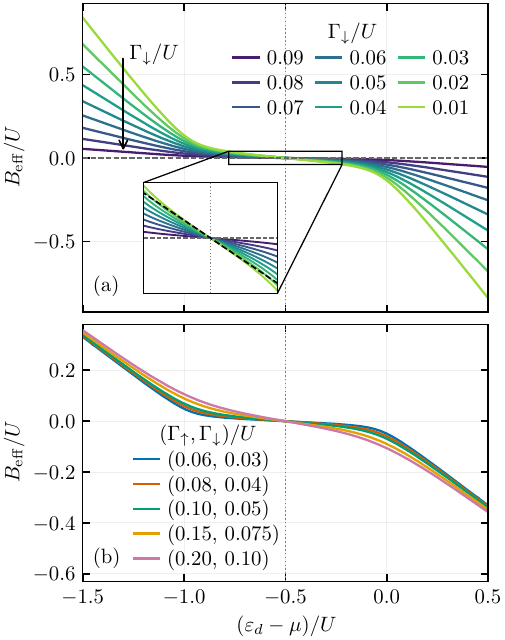}
\caption{
  Effective field $B_{\rm eff}=-B_{\rm canc}$ as a function of the level position. (a)~Fixed $\Gamma_\uparrow/U=0.1$ and varying $\Gamma_\downarrow$. (b)~Fixed $\Gamma_\uparrow/\Gamma_\downarrow=2$, implying $P=1/3$.
  %,  the three sets, which share $P = 1/3$, nearly coincide over the mixed-valence and empty-orbital regions.
The dotted line marks the particle-hole point.
The inset of (a) enlarges the region marked by the box, $-0.78<(\varepsilon_d-\mu)/U<-0.22$ and $-0.04<B_{\rm eff}/U<0.04$. In the inset, the horizontal dashed line marks $B_{\rm eff}=0$ and the black dashed line is the tangent at the particle-hole symmetric point to the curve for $\Gamma_\downarrow/U=0.01$.}
\label{fig:overview}
\end{figure}

We calculated the zero-temperature magnetization using the NRG Ljubljana code~\cite{vzitko2009energy,zitko_nrgljubljana_2026} through its TRIQS interface~\cite{parcollet2015triqs}.
For each set of parameters, Eq.~\eqref{eq:def-Bc} was solved by a bracketing/Newton root search at $101$ values of $\varepsilon _{d}-\mu$ on $[-U/2,\,+U/2]$ in steps of $0.01U$, with the stopping criterion $|m|<10^{-4}$. The NRG parameters of the root search were $\Lambda =3$ and $2000$ kept states \cite{Bulla08}.
The results are converged with respect to these parameters: we verified that $B_{\textrm{eff}}$ changes by less than $1\%$ over the whole range of $\varepsilon_d$ both when the discretization parameter is reduced to
$\Lambda=2$ and when the number of kept states is halved to $1000$.
The numerical uncertainty of the NRG results is well below their differences with the approximate expressions discussed below.
The half of the grid with $\varepsilon _{d} -\mu <-U/2$ shown in the figures is \emph{reconstructed} using Eq.~\eqref{eq:ph}, not searched independently.

Figure~\ref{fig:overview} presents the effective field $B_{\textrm{eff}}$ as a function of $\varepsilon_d/U$ for different values of $\Gamma_\uparrow$ and
$\Gamma_\downarrow$.
For all sets of parameters explored, $B_{\textrm{eff}}$ is a monotonic function of
$\varepsilon_d$, its magnitude increases with increasing
$\bar{\Gamma}$ or $\Delta \Gamma$, and
it does not present singularities, in contrast
to the perturbative expression Eq.~\eqref{pert} discussed below, which diverges for $\varepsilon_d=\mu$ and
$\varepsilon_d=\mu-U$.

In the local-moment regime [$(\varepsilon_d-\mu)/U$ near $-0.5$],
$B_{\rm eff}$ is approximately proportional to
$\Delta\Gamma=2P\bar{\Gamma}$, as expected from the lowest-order
perturbative result \cite{Martinek03b,Sindel07}: for the sets of
Fig.~\ref{fig:overview}, $B_{\rm eff}/\Delta\Gamma$ varies by less than
$10\%$. The remaining variation depends on $\bar{\Gamma}$ and not on
$P$, and is largely accounted for by the higher-order correction discussed in
Sec.~\ref{sec:approximations}.

Well outside this region, where the total occupancy at the impurity
$\left\langle n_{\uparrow }+ n_{\downarrow }\right\rangle = 2n$ is close to 0 or 2,
$B_{\rm eff}$ is instead proportional to $P$ and depends only weakly on
$\bar{\Gamma}$: at $(\varepsilon_d-\mu)/U=-1.5$, $B_{\rm eff}/(PU)$ lies
between 0.99 and 1.07 for all the sets of Fig.~\ref{fig:overview}.

\section{Approximations in different regimes}\label{sec:approximations}

To compare the numerical results with perturbative expressions used previously,  as well as an improved one explained below, in the magnetic regime, and with a simple approximation for the nonmagnetic regimes, we briefly discuss these approximations in this section.

\subsection{Limit I: Perturbations in the localized-moment regime}

\label{limit1}

In the singly-occupied regime $\mu -\varepsilon_{d},\,
U+\varepsilon_{d}-\mu\gg \Gamma_{\sigma}$, the impurity level is
renormalized by virtual charge fluctuations. For $B=V_{\sigma }=0$, the
ground state is degenerate with spin $\uparrow $ or $\downarrow $ at the
impurity. Including $V_{\sigma }$, the energy of the former is decreased by
second-order processes with intermediate states in which the localized
electron jumps to the conduction band above the Fermi level $\mu $ or a
conduction electron with spin down with energy below $\mu $ jumps to the
impurity. Adding all these processes, the correction to the energy for the
spin $\uparrow $ state is

\begin{equation}
\Delta E_{\uparrow }=-\int_{\mu }^{D}\mathrm{d}\epsilon \frac{|V_{\uparrow
}|^{2}\rho _{\uparrow }}{\epsilon -\varepsilon _{d\uparrow }}-\int_{-D}^{\mu
}\mathrm{d}\epsilon \frac{|V_{\downarrow }|^{2}\rho _{\downarrow }}{%
\varepsilon _{d\downarrow }+U-\epsilon },  \label{eup}
\end{equation}%
where each denominator corresponds to the difference in energy between the
excited state and the ground state. Contrary to previous treatments we
include the effect of the magnetic field on the impurity energy so that $%
\varepsilon _{d\uparrow }=\varepsilon _{d}+B/2$, $\varepsilon _{d\downarrow
}=\varepsilon _{d}-B/2$. Note that for perturbation theory to be valid, the
denominator should be much larger than the corresponding
$\Gamma _{\sigma }$.

The expression for $\Delta E_{\downarrow }$ takes the same form as that
for $\Delta E_{\uparrow }$ interchanging spins. Then, integrating, using
Eqs.~(\ref{def}),  expanding the result to linear order in $B$, and taking
$B=-B_{\mathrm{eff}}$ as the cancelling field, one obtains

\begin{eqnarray}
B_{\mathrm{eff}} &=&\Delta E_{\uparrow }-\Delta E_{\downarrow }\simeq B_{\mathrm{eff}}^{0}+\kappa B_{\mathrm{eff}},  \label{Befk} \\
B_{\mathrm{eff}}^{0} &=&\frac{\Delta \Gamma }{\pi }\ln \left[ \frac{(\mu
-\varepsilon _{d})(\varepsilon _{d}+U+D)}{(D-\varepsilon _{d})(\varepsilon _{d}-\mu +U)}\right]   \notag \\
&\simeq &\frac{2\bar{\Gamma}P}{\pi }\ln \left( \frac{\mu -\varepsilon _{d}}{%
\varepsilon _{d}-\mu +U}\right) ,  \label{pert} \\
\kappa  &=&\frac{\bar{\Gamma}}{\pi }\left[ \frac{1}{\mu -\varepsilon _{d}}
+\frac{1}{\varepsilon _{d}+U-\mu }\right.   \notag \\
&&\left. -\frac{1}{D-\varepsilon _{d}}-\frac{1}{\varepsilon _{d}+U+D}\right] ,
\label{eq:kappa}
\end{eqnarray}
where in the third line we have assumed $D$ much larger than the other
energies involved. The expression for $B_{\mathrm{eff}}^{0}$ has been
obtained before \cite{Martinek03b,Konig03,Braun04,Sindel07,Hauptmann08}.
Replacing the argument of the logarithm by its absolute value in
the last form of Eq.~\eqref{pert} yields the formula used to interpret recent experiments \cite{Zhang26,Greule26,Greule26b}.
We note, however, that the perturbative
expression is not valid for negative arguments because the unperturbed
ground state (for $V_{\sigma }=0$) is modified.

A related form has been derived introducing a lifetime $\tau =\hbar /\gamma $, which avoids the divergence \cite{Reina25}
\begin{equation}
B_{\mathrm{eff}}^{0}=\frac{\Delta \Gamma }{2\pi }\,\ln \left[ \frac{(\mu
-\varepsilon _{d})^{2}+\gamma ^{2}}{(\mu -\varepsilon _{d}-U)^{2}+\gamma ^{2}%
}\right] .  \label{pert2}
\end{equation}

For $\gamma =\bar{\Gamma}$, the regularization reduces the magnitude of
$B_{\mathrm{eff}}^{0}$ with respect to the last form of Eq.~\eqref{pert} by a relative amount
$\simeq 4(\bar{\Gamma}/U)^{2}$ near the symmetric point (about $2\%$ for
$\bar{\Gamma}/U=0.075$), which increases as the charge degeneracy points
are approached.

In contrast, the correction due to $\kappa $, from
Eq.~(\ref{Befk}),
\begin{equation}
B_{\mathrm{eff}}= B_{\mathrm{eff}}^{0}/(1-\kappa ),
\label{Bk}
\end{equation}
where $B_{\mathrm{eff}}^{0}$ is given by the first form of Eq.~(\ref{pert}), is important to obtain the correct slope
near the symmetric point, as we show below comparing with NRG results. Note
that this expression is valid for  $\kappa \ll 1$.

The factor $1-\kappa $
has a simple physical meaning. By the Hellmann--Feynman theorem, $\partial
E_{\sigma }/\partial B=\langle S_{z}\rangle $, so that $\kappa $ is the
fraction of the impurity moment, averaged over both spin states, that is
lost due to the admixture of the empty and doubly occupied configurations.
Since the applied field couples only to the impurity spin, a field larger
by a factor $1/(1-\kappa)$ is required to compensate the zero-field
splitting $B^0_{\rm eff}$.

\subsection{Limit II: two Lorentzians for the non-magnetic case}

\label{sec:lorentz}

In this section, we propose a simple approximation, in particular for the
cases in which the occupancy of the impurity is near 0 or 2.

Take the impurity spectral function in each spin channel to be a Lorentzian
of half-width $\Gamma _{\sigma }$ centred on an effective level $E_{\sigma }$. At zero temperature the occupancy is
\begin{eqnarray}
\langle n_{\sigma }\rangle &=&\int_{-D}^{\mu }\!\mathrm{d}\omega \;
\frac{1}{\pi }\frac{\Gamma _{\sigma }}{(\omega -E_{\sigma })^{2}+\Gamma _{\sigma }^{2}}  \notag \\
&\simeq &\frac{1}{2}+\frac{1}{\pi }\arctan \!\frac{\mu -E_{\sigma }}{\Gamma
_{\sigma }},  \label{eq:occ}
\end{eqnarray}
where we have assumed $D\gg |E_{\sigma }|,\Gamma _{\sigma }$.

With the field of Eq.~\eqref{ham} and a mean-field treatment of $U$, the
effective levels are
\begin{equation}
E_{\uparrow }=\varepsilon _{d}+U\left\langle n_{\downarrow }\right\rangle +%
\tfrac{B}{2},\qquad E_{\downarrow }=\varepsilon _{d}+U\left\langle
n_{\uparrow }\right\rangle -\tfrac{B}{2}.  \label{eq:levels}
\end{equation}
Imposing the cancellation condition 
$\left\langle n_{\uparrow }\right\rangle = \left\langle n_{\downarrow }\right\rangle \equiv n$, Eq.~\eqref{eq:occ}
leads to
\begin{equation} 
  \frac{\mu -E_{\uparrow }}{\Gamma _{\uparrow }}=\frac{\mu -E_{\downarrow }}{\Gamma _{\downarrow }}.  \label{eq:reduced}
\end{equation}
From  Eq.~\eqref{eq:levels} one obtains
\begin{equation}
\Bc = -\,2P\,\bigl(\mu - \varepsilon _{d} - U n \bigr)
\label{eq:lorentz}
\end{equation}
with $P$ from Eq.~\eqref{def}. Three features are worth stating.

\emph{(i) The explicit prefactor depends only on the ratio of the widths}. In fact, it is known that for large $U$, the width of
the charge-transfer peaks near $\varepsilon _{d}$ and $\varepsilon _{d}+U$
is twice that of the non-interacting case \cite{Fer18,Logan98,Pru89}. However, in our
case, doubling $\Gamma _{\uparrow }$ and $\Gamma _{\downarrow }$ together
leaves $B_{\mathrm{canc}}$ unchanged  at fixed $n$, in sharp contrast with the
exchange-field logarithm of Sec.~\ref{limit1}, whose prefactor is
$\Delta \Gamma =2\bar{\Gamma}P$. This is the cleanest experimental signature
separating the two regimes, and is consistent
with the previous discussion of Fig.~\ref{fig:overview}.

\emph{(ii) At $U = 0$ it is exact in the wide-band limit}. The Lorentzian form of Eq.~\eqref{eq:occ} is the exact non-interacting spectral function.
Then, from Eq.~\eqref{eq:lorentz} at $U = 0$,
$B_{\mathrm{canc}} = 2P(\varepsilon_d-\mu)$ solves $n_\uparrow =n_\downarrow$ identically. Thus, in the wide-band limit
$B_{\mathrm{canc}}$ is also linear in $\varepsilon_d-\mu$.

\emph{(iii) The occupancy closes the equation.} Substituting Eq.~\eqref{eq:lorentz} and $E_\uparrow$ from Eq.~\eqref{eq:levels} into Eq.~\eqref{eq:occ} gives a self-consistency equation for $n$
\begin{equation}
n=\frac{1}{2}+\frac{1}{\pi }\arctan \!\left[ \frac{(\mu -\varepsilon_{d}-Un)}{\,\bar{\Gamma}}\right] ,  \label{eq:selfcons}
\end{equation}
which is obtained using $(1+P)=\Gamma_\uparrow/\bar{\Gamma}$.
The corresponding effective field is $\Beff=2P(\mu-\varepsilon_d-Un)$.

In the two limits $ n \rightarrow 0$ (empty orbital, $\varepsilon _{d}\gg \mu $) and $ n \rightarrow 1$ (doubly
occupied, $\varepsilon _{d}\ll \mu -U$), Eq.~\eqref{eq:lorentz} collapses to
a resonant level pinned to the active charge transition,
\begin{equation}
B_{\mathrm{eff}}\,\rightarrow \,2P(\mu -\varepsilon_{d})\quad \text{and}
\quad B_{\mathrm{eff}}\,\rightarrow \,2P(\mu -\varepsilon_{d}-U),
\label{eq:charge-state}
\end{equation}
respectively. This pair is antisymmetric about
$\varepsilon _{d}-\mu=-U/2$ by
construction and is plotted as the \textquotedblleft charge-state
limit\textquotedblright\ in Fig.~\ref{fig:two-limits}.

\section{Comparison between NRG and simplified formalisms}

\label{sec:tests}

\begin{figure}[htb]
\centering
\includegraphics[width=\linewidth]{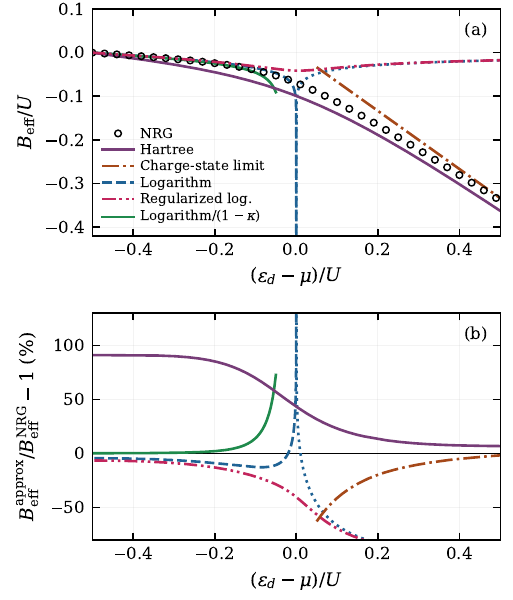}
\caption{
Effective exchange field for $\Gamma_\uparrow/U=0.10$ and $\Gamma_\downarrow/U=0.05$ in the range $-U/2\leq\varepsilon_d-\mu\leq U/2$; the results for
$\varepsilon_d-\mu<-U/2$ follow from Eq.~\eqref{eq:ph}.
(a)~$\Beff=-\Bc$ obtained with NRG (open circles, every third grid point) compared with the
self-consistent Hartree approximation [Eqs.~\eqref{eq:lorentz} and \eqref{eq:selfcons}], the charge-state limits [Eq.~\eqref{eq:charge-state}],
the unregularized wide-band logarithm [last form of Eq.~\eqref{pert}], the regularized logarithm [Eq.~\eqref{pert2} with $\gamma=\bar{\Gamma}$], and the finite-band logarithm expression divided by $1-\kappa$ [Eq.~\eqref{Bk}].
(b)~Relative deviation of each approximation from the NRG result, in percent.
The logarithm is dashed in the singly occupied interval and dotted outside it, where its absolute-value continuation has no perturbative justification.
}
\label{fig:two-limits}
\end{figure}

%Figure~\ref{fig:overview}(a) The prefactor depends only on the hybridization ratio.  it vanishes when the two hybridizations are equal. 
%In panel (b), the curves approach one another on the nearly empty and nearly doubly occupied sides. This is consistent
%with the charge-state limits derived below, which depend on $P$ alone.
%At finite occupancy, the self-consistent Hartree  correction retains a width dependence,
%so exact coincidence is not expected throughout the  nonmagnetic regimes.

In Fig.~\ref{fig:two-limits}, we compare the effective exchange field $B_{\mathrm{eff}}$ obtained with NRG with the parameter-free approximations
discussed in the previous section. Well inside the local moment regime, where the impurity occupancy is near 1,
the perturbative logarithmic expression Eq.~(\ref{Bk}) describes accurately the numerical result. Equation~\eqref{pert} without the factor $1/(1-\kappa)$
is similar, but its slope near the symmetric point is inaccurate.
The regularized form, Eq.~\eqref{pert2} with $\gamma=\bar{\Gamma}$, removes the divergences, but it worsens the agreement with NRG in the local-moment regime, where this perturbative formula is expected to work, and it does not extend the range of validity of the perturbative result. At $\varepsilon_d=\mu$, Eq.~\eqref{pert2} underestimates the NRG field by about $40\%$ for all parameter sets studied.

The formalism based on two Lorentzians centered at the Hartree energies $E_\uparrow$ and $E_\downarrow$,
%charge-transfer energies $\varepsilon _{d}$ and $\varepsilon _{d}+U$,
Eqs. \eqref{eq:Beff}, \eqref{eq:lorentz} and \eqref{eq:selfcons}, describes qualitatively
$B_{\mathrm{eff}}$ in the non-magnetic regimes, in which the occupancies are either $\approx 0$ or $\approx 2$.

The analytical formula and the formalism based on two Lorentzians fail to describe $B_{\mathrm{eff}}$ in the intermediate-valent cases, where the occupancy changes as a function of $\varepsilon _{d}$.

\section{Summary and discussion}

\label{sum} 

Using the numerical renormalization group (NRG), we calculate the effective exchange field $B_{\mathrm{eff}}$ acting on a localized magnetic moment described by the single-impurity Anderson model, arising from the spin polarization of the conduction band. This effective field is relevant to experiments involving transport through quantum dots and to experiments combining electron spin resonance with scanning tunneling microscopy (ESR-STM). In many such experiments, $B_{\mathrm{eff}}$ is estimated using an analytical expression derived from perturbation theory in the hybridization $V_\sigma$.

We find that this perturbative expression, corrected by a factor
$1/(1-\kappa)$ [Eqs.~\eqref{Bk} and \eqref{eq:kappa}]
is quantitatively accurate deep in the local-moment regime, where the impurity occupancy is close to one electron, but breaks down in the intermediate-valence regimes, where the occupancy fluctuates predominantly between zero and one or between one and two electrons. We also develop a simple formalism that qualitatively describes the behavior in the nearly empty and nearly doubly occupied regimes. However, the crossover from these regimes to the local-moment regime appears to be described accurately only by the full NRG calculation.

The assumption that the effective field introduced by the tip is the negative of the field required to obtain equal occupations of both spins,
Eq. (\ref{eq:Beff}), may be questionable in the intermediate-valence and nonmagnetic regimes. This issue might be studied by calculating the dynamical response of the system to a microwave.

Recent ESR-STM experiments have reported strong variations of $B_{\mathrm{eff}}$ as the applied d.c. potential is varied, thereby changing the chemical potential relative to the impurity level. Our results suggest that such behavior may be associated with changes in the impurity valence that are not captured by the perturbative expression. We believe that our results provide useful guidance for interpreting ESR-STM experiments, an area of research that is currently receiving considerable attention.

\section*{Acknowledgments}
This work was supported by the Consejo Nacional de Investigaciones Científicas y Técnicas (CONICET), Argentina, under PIP Grant No. 11220250100515CO.  We acknowledge the Texas Advanced Computing Center (TACC) for providing the computational hardware and the Physics Department at Centro Atómico Bariloche (CNEA) for hosting and operating the HPC cluster used in this work.

\bibliography{Bnrg}

\end{document}